\documentclass[11pt]{article}

\usepackage[T1]{fontenc}
\usepackage{lmodern, microtype}
\usepackage{bigints}
\usepackage[left=1.3in, right=1.3in, top=1.25in, bottom=1.25in]{geometry}
\usepackage[small]{titlesec}
\usepackage{mathtools,comment,paralist}
\usepackage{mathtools}
\usepackage{pgfplots}
\usepgfplotslibrary{fillbetween}
\usepgfplotslibrary{groupplots}
\pgfplotsset{compat=1.18}
\usepackage{epigraph}
\usepackage{bbm}
\usepackage{xcolor}
\usepackage{amssymb}
\usepackage{fancyhdr}

\usepackage{amssymb,amsmath,amsthm,fancyhdr,bbm}
\usepackage{tikz}
\usepackage{subcaption}

\usepackage{xcolor}
\usepackage{bigints}
\usepackage{soul}
\usepackage{hyperref}
\hypersetup{
  colorlinks=true,
  linkcolor=blue,
  citecolor=red
}
\usepackage{natbib}
\usetikzlibrary{shapes.geometric}
\setcitestyle{authoryear,open={(},close={)}}
\makeatletter

\newtheorem{theorem}{Theorem}
\newtheorem{lemma}{Lemma}
\newtheorem*{lemma*}{Lemma}

\newtheorem*{axiom*}{Axiom}
\newtheorem{proposition}{Proposition}

\newtheorem{corollary}{Corollary}

\newtheorem*{theorem*}{Theorem}

\newtheorem{definition}{Definition}
\newtheorem*{definition*}{Definition}
\usepackage{graphicx}
\usepackage{pstricks, enumerate, pst-node, pst-text, pst-plot}

\usepackage{accents}

\def\Pr{\mathbb{P}}

\usepackage{xparse}
\DeclareDocumentCommand\Pr{ m g }{\ensuremath{
    {   \IfNoValueTF {#2}
      {\mathbb{P}\left[{#1}\right]}
      {\mathbb{P}\left[{#1}\middle\vert{#2}\right]}%
    }
}}
\DeclareDocumentCommand\E{ m g }{\ensuremath{
    {   \IfNoValueTF {#2}
      {\mathbb{E}\left[{#1}\right]}
      {\mathbb{E}\left[{#1}\middle\vert{#2}\right]}%
    }
}}

\newtheorem*{lemma2prime}{Lemma 2$'$}
\newtheorem*{lemma3prime}{Lemma 3$'$}
\newtheorem*{prop5prime}{Proposition 5$'$}

\title{Learning Faster by Watching Others}
\author{Olga Rospuskova}
\date{}

\begin{document}

\maketitle

\begin{abstract}

Observing other agents strictly increases the speed of learning. We establish this result for rational long-lived agents who receive private signals every period and observe others’ past actions, with evidence favoring either state matched by equally informative evidence favoring the other. In addition, we establish lower bounds on this improvement that increase with group size. For Gaussian signals, observing even one other agent guarantees at least a 20.8\% improvement, approaching 50\% as group size increases. The same guarantees hold in the limit of weak binary signals. Finally, our results extend to arbitrary directed networks, with guarantees increasing in the number of observed agents.
    
\end{abstract}

\section{Introduction}

When choosing a product, making an investment, or adopting a new technology, people often rely on their own information, as well as learning from what others are doing. The latter seems attractive because other people may know things that we do not. Yet their decisions do not reveal what they actually know; they may simply be following one another rather than relying on their information. Indeed, an early mistake can spread through the group and lead many people to make the same wrong choice over a long period. In this paper, we ask whether observing others helps agents learn the truth faster in the long run, as compared to  relying only on their own information.

Consider a group of, say, ten agents who repeatedly decide whether to invest in a risky project. The project can be profitable or unprofitable, and its profitability does not change over time or depend on the agents' decisions. Each period, agents receive new private information about its prospects, such as positive or negative reports about the project's underlying technology. Suppose that these reports indicate the true state with probability $p=0.55$, independently across investors and periods, conditional on the state. Investors receive reports regardless of their decisions and can revise their decisions every period. They can rely only on their own private reports, which we call autarky learning, or also observe the past decisions of other investors, which we call group learning.

Suppose that the two states are equally likely and that investors receive payoff 1 for choosing the action corresponding to the true state and 0 otherwise. Investors are myopic but Bayesian, meaning that each investor chooses the action that maximizes his expected payoff given all available information, without considering how his decision may influence others in the future. Their decisions depend on their posterior log-likelihood ratios, which combine their own private information with the information contained in others' past decisions. Positive values favor the profitable state and negative values favor the unprofitable state.

Consider a profitable project for which seven of ten investors initially receive negative reports. Such a realization occurs with probability about 7.5\%. Since first-period decisions reveal private reports, every investor observes that the majority of reports favor the wrong state and thus believes that the project is unprofitable. Even if an investor receives a positive report in period 2, he still believes that the project is unprofitable. The same is true after two or three consecutive positive reports. Thus, no investor invests in periods 2, 3 and 4, regardless of the reports
received. During these periods, the group generates 30 new private reports, but each investor observes only his own three, while the other 27 remain hidden because decisions do not reveal the new information.

Eventually, some agent may accumulate enough favorable private evidence to switch to investing. This switch is informative and may trigger further switches. Having many investors then becomes an advantage. As decisions begin to change, information from many independent signal streams can reach the rest of the group and improve learning.

\begin{figure}[t]
    \centering
    \includegraphics[scale = 0.5]{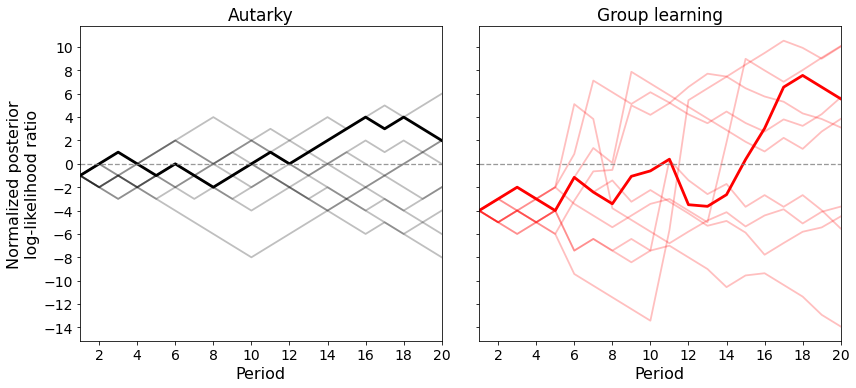}
 
    \caption{The figure shows trajectories of the normalized posterior log-likelihood ratio under autarky (left panel) and group learning (right panel) for a group of ten agents with binary signals of precision $0.55$. All simulations start with seven low and three high signals and follow an agent who initially receives a low signal. One of the ten trajectories in each regime is highlighted.}
    \label{fig:example}
\end{figure}

Figure~\ref{fig:example} illustrates how learning evolves under two regimes using several simulated histories conditional on the initial wrong majority. Under autarky, an investor learns only from his own private reports and therefore learns relatively slowly. Under group learning, the wrong initial majority can delay correction, but the investor can eventually benefit from information accumulated by others. Once decisions begin to change, new information can lead to large and sudden changes in beliefs, potentially accelerating learning.

The two forces, therefore, work in opposite directions. Under autarky, the investor learns from only one stream of private information. Under group learning, more investors generate more private information, which can improve learning. However, this additional information is observed only through others' decisions, so some of it may remain hidden and slow down learning. Thus, it is not obvious whether group learning leads to faster learning in the long run. To study this question, we compare the asymptotic rates at which the probability of incorrectly identifying the state declines under group learning and autarky.

Our first result is that learning in groups cannot reduce the asymptotic learning rate,  regardless of the group size and the form of the signal distribution (Proposition~\ref{prop:weak-inequality}). The intuition is simple. Agents in groups have access to all the information they would have under autarky, together with the past actions of others. Because additional information cannot increase the probability of incorrectly identifying the state on average, it also cannot reduce the asymptotic learning rate. However, it does not tell us whether social learning actually makes learning faster.  

In our main result, we show that the improvement is indeed strict: group learning leads to a higher asymptotic learning rate for any group of at least two agents (Theorem~\ref{thm:rn>r1}). Moreover, we establish lower bounds on the improvement that increase with group size. To establish this result, we additionally assume that private signals are symmetric across states. By this, we mean that there is a one-to-one correspondence between signal realizations such that exchanging the two states also exchanges the distributions  of the corresponding signals. Equivalently, evidence favoring either state has an equally informative counterpart favoring the other. Generally, this assumption does not require any specific form of the signal distribution, and particularly it is satisfied by standard binary and Gaussian signal distributions.

Our proof builds on large deviation techniques to study the probability of mistakes over long horizons. These techniques allow us to characterize how the probability of misleading private information declines as agents accumulate signals. A crucial additional ingredient is the Bhattacharyya distance \citep{bhattacharyya1943measure}, which measures the overlap between signal distributions under the two states. Under symmetry, this distance coincides with the autarky learning rate, allowing us to separate the contribution of an agent’s own information from that of others. We then bound the probability of a mistake in a way that isolates the information conveyed by others’ actions. We therefore compare two distributions of action histories. The agent’s own signals have the same distribution in both, while the other agents’ signals are drawn under high state in one and under low state in the other. 
To bound how similar these distributions can be, we consider the most recent actions of all other agents. For any configuration of these actions, one group of agents makes mistakes under one distribution, while the remaining agents make mistakes under the other. We show that the probabilities of these simultaneous mistakes decrease exponentially over time. Combining these bounds gives a strict improvement over the autarky learning rate, with guarantees that increase with group size.

We also quantify the guaranteed improvement for two classes of signal distributions. For Gaussian signals, group learning increases the asymptotic learning rate by at least 20.8\%, even in a group of just two agents. Our bounds increase with group size, approaching a 50\% improvement as the number of agents grows (Proposition~\ref{prop:gaussian}). For binary signals, the bounds approach the same guarantees as private signals become less informative (Propositions~\ref{prop:binary} and \ref{prop:binary_uninformative}). The actual improvement, however, can be much larger and, as we conjecture, may also increase with group size, although we do not establish monotonicity of learning rates in the number of agents. 

In practice, people rarely observe everyone's decisions. Instead, they learn from friends, colleagues, or particular individuals, such as public figures and celebrities. In particular, these relationships can be asymmetric, i.e. one person may follow another without being followed back. We show that strict improvement in learning rate also holds on networks, where each agent observes only a fixed set of others (Theorem~\ref{thm:network}). The key requirement is that the observation structure is common knowledge. An agent's decision depends on whose actions he observes, which in turn depend on observations of others. Knowing the observation structure therefore helps agents understand how these decisions are formed. Under these conditions, even observing just one other agent is enough to strictly improve the asymptotic learning rate, and the guaranteed improvement increases with the number of observed agents.

\subsection{Related Literature}

This paper contributes to the literature on social learning and the aggregation of information while observing others' actions. Early works show that rational behavior can lead to herding \citep{banerjee1992simple} and information cascades \citep*{bikhchandani1992theory}. Herding occurs when agents follow others and make the same choice. In an information cascade, social information becomes so strong that agents make the same decision regardless of their private signals. As a result, agents may fail to aggregate the available information and never learn the true state. \cite{smith2000pathological} show that, with common preferences, agents eventually learn the state if and only if private-signal log-likelihood ratios are unbounded above and below. \cite*{acemoglu2011bayesian} extend the model of sequential learning to networks and show that unbounded private-signal likelihood ratios and sufficiently expanding observation structure guarantee asymptotic learning. For a survey of social learning and information cascades, see \cite*{bikhchandani2024information}.

In the papers discussed above, each agent makes a single decision about an unknown state. However, in many settings, agents interact repeatedly and can revise their actions. Allowing for such revisions, \cite*{gale2003bayesian} study myopic Bayesian agents on networks and show that, under a connectedness condition, agents eventually reach a common action, although this action need not be correct. \cite*{mossel2014asymptotic}
show that agents learn the true state with high probability as the network grows. \cite*{mossel2015strategic} instead study forward-looking agents and show that learning is guaranteed on large networks where each agent observes a bounded number of others and information can flow in both directions through paths of bounded length. Unlike our model, these papers assume that agents receive private signals only initially.

While these papers focus on eventual learning, another strand of the literature studies the speed of learning. \cite{vives1993fast} analyzes rational learning through market prices and demonstrates that learning an asset's value can be slow when agents infer others' private information from prices. \cite*{hann2018speed} study learning rates in a sequential model and show that observing actions leads to slower learning than observing private signals directly. Particularly, under Gaussian signals, learning from actions is subexponential. These results illustrate how indirect access to information can slow down learning.

The paper most closely related to ours is by \cite*{harel2021rational}, who study rational groupthink in the same complete-network setting. They show that agents may maintain an incorrect consensus for long periods, limiting their learning rates. For Gaussian signals, the rate cannot exceed four times the autarky rate, regardless of group size. Both papers use large-deviation techniques, but establish different bounds. \cite{harel2021rational} use a fixed-point argument to study persistent wrong consensus and establish upper bounds. We instead use the Bhattacharyya distance to separate the autarky rate from the additional information conveyed by others' actions, establishing strict improvement under symmetric signals. They also study asymmetric observation structures, showing one-way observation can lead to faster learning than mutual observation. Our network result establishes strict improvement for general fixed observation structures, provided each agent observes at least one other agent.

\cite*{huang2024learning} extend the analysis to more general social networks and allow for both myopic and forward-looking agents. Each agent receives a new private signal every period and observes his neighbors' past actions. They show that, on strongly connected networks, all agents learn at the same rate. Assuming bounded private-signal log-likelihood ratios, they establish an upper bound on this rate that is independent of network size and structure. Thus, like \cite{harel2021rational}, they show that even large groups cannot aggregate information as efficiently as if private signals were directly shared. They leave open whether group learning is strictly faster than under autarky, even for two myopic agents. We answer this question affirmatively under symmetric private signals.

\cite{brandl2026social} also studies repeated social learning on networks, but allows agents to follow arbitrary strategies rather than restricting attention to myopically optimal Bayesian strategies. He shows that, regardless of network size, structure, or agents' strategies, the learning rate of at least one agent is bounded above. He also shows that, on sufficiently large strongly connected networks, a social planner can design strategies that allow every agent to learn at rates arbitrarily close to this bound. Thus, appropriately designed strategies can improve learning relative to autarky. Our result is different: we show that strict improvement arises from myopically optimal Bayesian decisions, without a planner directing agents' behavior. 

Finally, several experimental papers examine how people learn from others' decisions. \cite*{choi2005behavioral} study repeated learning in small networks and find that Bayesian learning theory explains much of the observed behavior. Their findings provide experimental support for using Bayesian learning as a benchmark. More directly related to our question, \cite*{agranov2026learning} study repeated learning with private signals and observations of others' past actions. They find that observing others' actions improves decision accuracy both when signals are private and when they are publicly shared. However, increasing group size from four to eight gives no significant improvement when agents observe only others' actions. Another question relevant to our setting is how network structure affects learning. In a sequential-learning experiment, \cite*{dasaratha2021experiment} find larger gains from social information in sparse networks than in dense ones, consistent with subjects neglecting correlations among observed actions. Although these experiments concern finite horizons, they illustrate how the benefits of social learning may depend on group size and network structure. 

\section{Model}
There is a set of agents $N= \{1, 2, \dots, n\}$ who repeatedly take actions at discrete times $t\in \{1,2, \ldots\}$. There is an unknown state of the world $\theta \in \{H, L\}$, which agents learn over time. The common prior over the two states is uniform.\footnote{The uniform prior is assumed only for convenience. The same results hold for any fixed non-degenerate prior. A non-uniform prior only adds a constant to posterior log-likelihood ratios, so asymptotic learning rates are unchanged.}

In every period $t$, agent $i$ chooses an action $a_{i, t}\in A$, where the set of actions $A$ is finite. Let $u:A\times \{H, L\} \to \mathbb{R}$ denote the payoff function, which is the same for every agent. We assume that there is a unique optimal action in each state, and we denote these actions by $$a_H = \arg\max_{a\in A} u(a, H), \quad a_L = \arg\max_{a\in A} u(a, L)$$
with $a_H\neq a_L$. 

In every period $t$, before choosing an action, agent $i$ receives a private signal $s_{i, t}\in \mathcal{S}$, where $\mathcal{S}$ is a measurable space. Agents are rational but myopic, i.e. in each period they choose an action that maximizes their current expected utility given the information available to them. 

We consider two types of learning---autarky and group learning. In autarky, each agent learns only from his own private signals, while under group learning, they also use the information contained in others' past actions. 

Let $s_i^t = (s_{i, 1}, s_{i,2}, \ldots, s_{i, t})$ denote the sequence of signals received by agent $i$ up to period $t$. Under autarky,  agent $i$ in period $t$ chooses 
$$a_{i, t}\in \arg\max_{a\in A} \mathbb{E}\left[u(a, \theta)|s_i^t\right].$$

Conditional on the state $\theta$, signals are i.i.d. across agents and time. Let $F_H$ and $F_L$ denote the signal distributions under states $H$ and $L$. Suppose that they admit densities $f_H$ and $f_L$ with respect to a common reference measure $\nu$, i.e. $f_{\theta} =dF_{\theta}/d\nu$ with $\theta\in \{H, L\}$. Let $\mathbb{P}_H(\cdot) = \mathbb{P}(\cdot|\theta = H)$ and $\mathbb{P}_L(\cdot) = \mathbb{P}(\cdot|\theta = L)$.

To measure the contribution of an agent's own private signals to learning about the state, we use the log-likelihood ratio. Given signal $s$, let $$l(s) = \log \frac{f_H(s)}{f_L(s)}.$$

We make three standard assumptions about the distributions of signals. First, $F_H$ and $F_L$ are mutually absolutely continuous. Under this assumption, signals are not perfectly revealing, and $l(s)$ is finite almost surely. Second, signals are informative, i.e. $F_H \neq F_L$. 
Finally, $\mathbb{E}[l(s)|\theta = H] = \mathbb{E}_H[l(s)] < \infty$, and similarly, $-\mathbb{E}_L[l(s)] = - \mathbb{E}[l(s)|\theta = L] < \infty$, so every signal contains a finite expected amount of information.

Under autarky, an agent's posterior belief, and hence his optimal action, is determined by the cumulative log-likelihood ratio of his private signals. For agent $i$, define $$L_i(t) = \sum_{k=1}^t l(s_{i, k}).$$
A positive value of $L_i(t)$ means that agent $i$ believes that state $H$ is more likely, while a negative value favors state $L$.

In group learning, agents must also account for the information contained in the past actions of others. Let $a^{t-1}_{(n)}=(a_1^{t-1}, \ldots, a_{n}^{t-1}) =  (a_i^{t-1}, a_{-i}^{t-1})$ denote the history of these actions up to period $t-1$. We sometimes make the dependence on the group size $n$ explicit when it is needed. Otherwise, we suppress $(n)$ from the notation. 
Under group learning, agent $i$ in period $t$ chooses $$a_{i, t}\in \arg\max_{a\in A} \mathbb{E}\left[u(a, \theta)|s_i^t, a^{t-1}\right].$$ 

Each agent $i$ follows a strategy that determines his action at each time $\tau$ based on his private signal history and the past actions of the other agents. Formally, let 
$$\sigma_{i, \tau}: \mathcal{S}^\tau \times A^{(n-1)(\tau-1)} \to A$$
denote agent $i$'s strategy at time $\tau$. For each agent $i$, let
$$\mathcal{S}_i(a^{t-1}) = \{s_i^{t-1}: \sigma_{i, \tau}(s_i^\tau, a_{-i}^{\tau-1}) = a_{i, \tau} \ \text{for every $\tau \leq t-1$}\}.$$ Thus, $\mathcal{S}_i(a^{t-1})$ is the set of private signal histories  consistent with $i$'s actions in $a^{t-1}_i$, given the actions of the other agents $a^{t-1}_{-i}$. The set of joint signal histories consistent with $a^{t-1}$ is therefore 
$$\mathcal{S}(a^{t-1}) = \prod_{i=1}^n \mathcal{S}_i(a^{t-1}).$$

Because private signals are independent across agents conditional on the state, for $\theta\in \{H, L\}$, $$\mathbb{P}_{\theta}(\mathcal{S}(a^{t-1})) = \prod_{i=1}^n\mathbb{P}_\theta(\mathcal{S}_i(a^{t-1})).$$
Note that the sets $(\mathcal{S}(a^{t-1}))_{a^{t-1}}$ form a partition of the space of joint private signal histories.

So, in group learning, in addition to his private evidence $L_i(t)$, agent $i$ learns from the information contained in the observed action history. We call it the social log-likelihood ratio and denote it by $R_i(a^{t-1})$:
$$R_i(a^{t-1}) = \log \frac{\mathbb{P}_H(\prod_{j\neq i} \mathcal{S}_j(a^{t-1}))}{\mathbb{P}_L(\prod_{j\neq i} \mathcal{S}_j(a^{t-1}))} = \sum_{j\neq i}\log \frac{\mathbb{P}_H( \mathcal{S}_j(a^{t-1}))}{\mathbb{P}_L( \mathcal{S}_j(a^{t-1}))},$$
where the second equality follows from conditional independence across agents. 

Thus, under the uniform prior, agent $i$'s posterior log-odds are $L_i(t) + R_i(a^{t-1})$. In particular, agent $i$ believes that state $H$ is more likely than $L$ whenever this expression is positive. Since the action set is finite,  actions $a_H$ and $a_L$ are uniquely optimal in their respective states, and so sufficiently strong belief in $H$ leads the agent to choose $a_H$, and sufficiently strong belief in $L$ leads him to choose $a_L$.

In this paper, we are interested in the asymptotic rate of learning. In particular, we ask whether group learning allows the agent to learn the state exponentially faster as $t$ grows. To this end, we first introduce the asymptotic learning rates. For $n\geq 1$, define 
$$r_n = \liminf_{t\to \infty} -\frac{1}{t} \log \mathbb{P}_H \left (L_i(t) + R_i^{}\left(a^{t-1}_{(n)}\right)<0\right),$$
i.e. the exponential rate at which the probability that agent $i$ favors $L$ when the true state is $H$ declines over time.\footnote{We measure learning errors in terms of beliefs rather than actions. Under symmetric state-matching payoffs, the two coincide. However, we do not impose this restriction on payoffs in our model.}  We focus on state $H$ without loss of generality. One could analogously define the learning rate conditional on $L$, and all results below would follow by the same arguments, with the roles of $H$ and $L$ interchanged. 

For autarky $R_i\left(a^{t-1}_{(1)}\right) = 0$, so $$r_1 = \liminf_{t\to \infty} -\frac{1}{t} \log \mathbb{P}_H \left (L_i(t) <0\right).$$

By standard large-deviation results, the limit exists. Moreover,
$$\mathbb{P}_H(L_i(t)<0) = \exp(-r_1t + o(t)),$$
where \begin{align}\label{eq:r1}
    r_1 = \sup_{\lambda\in [0,1]} \left(-\log \mathbb{E}_H[\exp(-\lambda l(s))]\right).\end{align}

Our question is how the group learning rate differs from the autarky learning rate. Particularly, we ask whether $r_n > r_1$. 

\section{Improvement in Learning Rates from Group Learning}


In this section, we study how observing others' actions affects the asymptotic rate of learning. We first show that group learning is strictly faster than individual learning: for every group of at least two agents, learning errors disappear at a strictly larger exponential rate than in autarky. We then discuss the proof ideas and explain why observing others' actions generates this improvement. Finally, we derive quantitative guarantees for the two special classes of signal distributions---Gaussian and binary signals.

\subsection{Group Learning is Strictly Faster}\label{sec:group-learning-faster-general-thm}

We begin by showing that group learning cannot reduce the asymptotic learning rate relative to autarky. Intuitively, moving from autarky to group learning expands each agent's information. Indeed, the agent keeps the same private-signal history and additionally observes others' past actions. With more information, the agent can make a more accurate inference about the state, which leads to better decisions on average and a weakly higher asymptotic rate.

\begin{proposition}\label{prop:weak-inequality} For every $n\geq 2$, the group learning rate is weakly higher than the autarky learning rate, that is $$r_n\geq r_1.$$
    
\end{proposition}

\begin{proof}[Proof of Proposition~\ref{prop:weak-inequality}]
    Let $\mathcal{E}_i^{(1)} = s_i^t$ and  $\mathcal{E}_i^{(n)} = (s_i^t, a^{t-1}_{-i})$. The experiment $\mathcal{E}_i^{(1)}$ is a garbling of $\mathcal{E}_i^{(n)}$, since it is obtained by the state-independent projection $(s_i^t, a_{-i}^{t-1})\mapsto s_i^t$. Hence, by Blackwell's theorem, $$\mathcal{E}_i^{(n)}\succeq_B \mathcal{E}_i^{(1)}.$$

Since the optimal prediction is the state with the higher posterior probability, Blackwell's theorem implies that the average probability of incorrectly identifying the state under group learning is weakly smaller than under autarky. Under the uniform prior, this gives
\begin{align*}
    \frac{1}{2}\mathbb{P}_H\left(L_i(t)+R_i(a^{t-1})<0\right) + \frac{1}{2}\mathbb{P}_L\left(L_i(t)+R_i(a^{t-1})\geq 0\right) &\leq \frac{1}{2}\mathbb{P}_H\left(L_i(t)<0\right) \\
    & + \frac{1}{2}\mathbb{P}_L\left(L_i(t)\geq 0\right).
\end{align*}

Multiplying by $2$ and using that the second term on the left is non-negative gives
$$\mathbb{P}_H\left(L_i(t)+R_i(a^{t-1})<0\right) \leq \mathbb{P}_H\left(L_i(t)<0\right) + \mathbb{P}_L\left(L_i(t)\geq 0\right).$$

By the large-deviation characterization of $r_1$ in \eqref{eq:r1}, 
$$\mathbb{P}_H(L_i(t)<0) = \exp(-r_1t + o(t)).$$

The error probability under $L$ has the same exponential rate $r_1$. Indeed, for every $\lambda \in [0,1]$, 
$\mathbb{E}_L[\exp((1-\lambda) l(s))]=\mathbb{E}_H[\exp(-\lambda l(s))]$.
And hence,
$$\mathbb{P}_L\left(L_i(t)\geq 0\right) = \exp(-r_1t+o(t)).$$

Combining these asymptotic estimates with the previous inequality gives
\begin{align*}
\mathbb{P}_H\left(L_i(t)+R_i(a^{t-1})<0\right)
 \leq \exp(-r_1t+o(t)).
\end{align*}

Hence, by the definition of $r_n$, we obtain $r_n\geq r_1$.

\end{proof}


The argument behind the result should not be understood as saying that agents can ignore social information when it is misleading. They always update using the full history of observed actions. On some histories, private evidence may favor the true state while social information leads the agent to favor the wrong state, as in rational groupthink \citep{harel2021rational}. The agent cannot avoid such errors by relying only on private information, since he does not know when social information is misleading. Nevertheless, on average, using all available information yields a more accurate inference about the state than using private signals alone.

The same reasoning \textit{cannot} be applied to comparing $r_n$ with $r_{n-1}$ for $n>2$. Removing one agent changes the information available to the remaining agents and therefore changes the action histories they generate. Thus, there is no analogous Blackwell ordering of $(n-1)$- and $n$-agent experiments. 

The natural next question is whether this additional information yields a strict improvement over autarky, $r_n>r_1$. There are two forces behind this comparison. On the one hand, others' actions convey additional information and can therefore help an agent correct a mistaken belief. On the other hand, social learning can generate a persistent wrong consensus. Once agents coordinate on the wrong action, their actions can reinforce one another and reveal little of the underlying private information. The question is whether these two effects offset each other, or group learning ultimately leads to a strictly higher learning rate.

To establish a strict improvement, we impose one additional assumption on signals---symmetry. Informally, this means that exchanging the two states is equivalent to relabeling the signal realizations. Thus, neither state is inherently easier to identify. This is a reasonable assumption when the information-generating process does not systematically favor one state over the other. The assumption does not restrict the shape of either signal distribution, but only their relationship. For example, for real-valued signals, the distributions under the two states may be reflections of each other. It is satisfied by standard binary and Gaussian signal models, among many others. Symmetry allows us to express the autarky learning rate in terms of the overlap between the two signal distributions, which plays an important role in proving a strict improvement. We formalize this assumption as follows.

\begin{definition}
Signals are symmetric if there exists a $\nu$-measure-preserving involution
$T:\mathcal{S}\to\mathcal{S}$, that is, a map satisfying $T(T(s))=s$ for every
$s\in\mathcal{S}$ and $\nu(T^{-1}(E))=\nu(E)$ for every measurable set
$E\subseteq\mathcal{S}$, such that for $\nu$-almost every
$s\in\mathcal{S}$ $$f_H(s)=f_L(T(s)).$$ 
\end{definition}

Under this assumption, we show our main qualitative result. 

\begin{theorem}\label{thm:rn>r1}
Suppose that signals are symmetric. Then, there exists a strictly
increasing sequence of positive constants $(\eta_m)_{m\geq 1}$
such that, for every $n\geq 2$,
$$
r_n\geq r_1+\frac{\eta_{n-1}}{2}>r_1.
$$
\end{theorem}


The idea behind the proof is to separate what can already be learned from an agent's own signals from the additional information contained in others' actions. The difficulty of distinguishing the two states from the agent's own signal alone gives the autarky rate $r_1$. 
We then remove the informational contribution of the agent's own signals and ask whether the actions of the other agents still help distinguish between the two states. Once the contribution of the agent's own signal is removed, the overlap between the action-history distributions  associated with the two states decays exponentially over time. Thus, others' actions contribute a strictly positive additional learning rate.
\vspace{0.5cm}

Next we provide an outline of the proof of Theorem~\ref{thm:rn>r1}. The full derivation is given in Appendix~\ref{app:thm-main}. 

We begin by decomposing the probability of a learning error according to the realized action history. For each history $a^{t-1}$, we characterize the private-signal realizations that could have generated it and lead agent $i$ to believe that the wrong state is more likely. We call these signal realizations \textit{bad} for agent $i$.

Fix agent $i$ and a history $a^{t-1}$. For this history to occur together with a mistake by $i$, his private and social information must together favor the wrong state, while other agents' private signals must be consistent with the same action history. Conditional on the state $\theta$, let $\mathcal{B}_i^{\theta}(a^{t-1})$ denote the set of bad signal histories for agent $i$ up to period $t$. Under $H$,
$$\mathcal{B}_i^H(a^{t-1}) = \left\{s_i^t: s_i^{t-1}\in \mathcal{S}_i(a^{t-1}), L_i(t) + R_i^{}(a^{t-1})<0\right\}.$$

By independence across agents, conditional on $H$, the contribution of a fixed history $a^{t-1}$ to the probability of a learning error is 
$$\mathbb{P}_H\left(L_i(t) + R_i^{}(a^{t-1})<0, a^{t-1}\right) = \mathbb{P}_H\left(\mathcal{B}^H_i\left(a^{t-1}\right)\right)\prod_{j\neq i}\mathbb{P}_H\left( \mathcal{S}_j\left(a^{t-1}\right)\right).$$

The next step is to separate the autarky benchmark from the additional information contained in others' actions. With only his own signals, agent $i$'s error probability decays at rate $r_1$. We want to factor this rate out of the probability above and then ask whether the action history contributes an additional exponential gain. 

For this purpose, we introduce the midpoint distribution with density 
$$f_M(s) = \frac{\sqrt{f_H(s)f_L(s)}}{\int_\mathcal{S} \sqrt{f_H(x) f_L(x)}d\nu(x)}$$
and let $\mathbb{P}_M$ denote the i.i.d. product law over signal histories induced by $f_M$.\footnote{Formally, for any $m\geq 1$ and for a set of signals $E\subseteq \mathcal{S}^m$, define $$\mathbb{P}_M(E) = \int_E\prod_{k=1}^m f_M(s_k) d\nu^m (s_1, s_2, \ldots, s_m).$$}

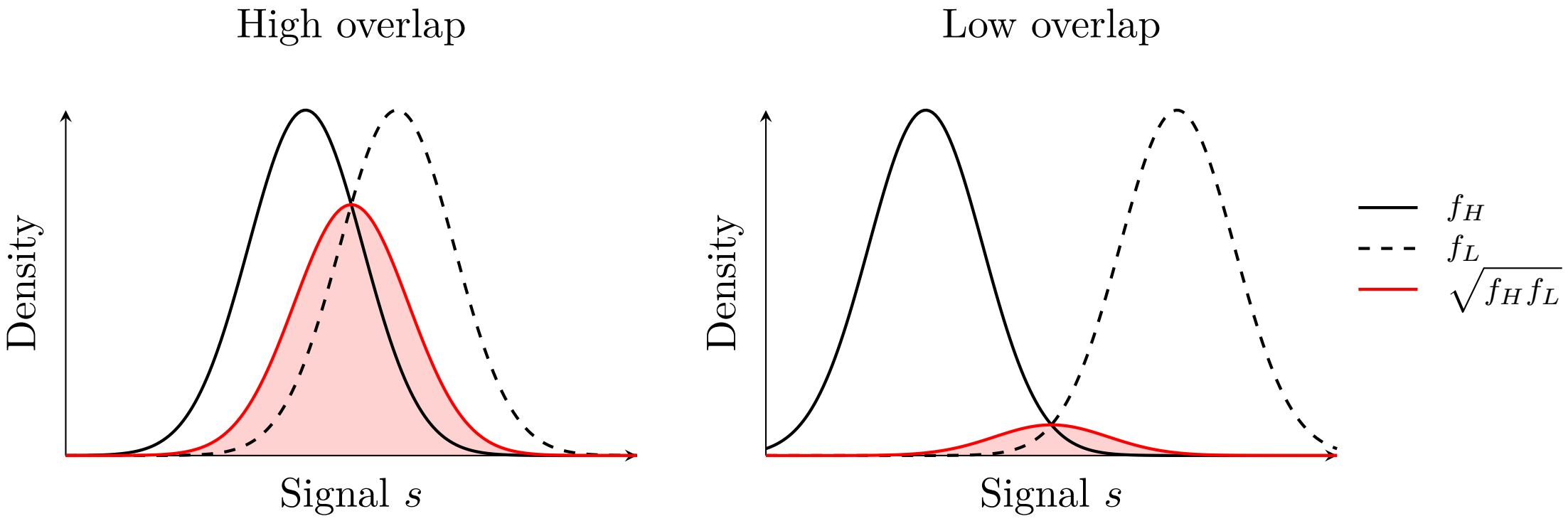
\begin{figure}[t]
\centering
\begin{tikzpicture}
\begin{groupplot}[
    group style={group size=2 by 1, horizontal sep=1.2cm},
    width=0.46\textwidth,
    height=0.32\textwidth,
    domain=-5:5,
    samples=200,
    ymin=0,
    axis lines=left,
    xlabel={Signal $s$},
    ylabel={Density},
    xtick=\empty,
    ytick=\empty,
    enlargelimits=false,
    clip=false,
    title style={
        at={(axis description cs:0.5,1.08)},
        anchor=south,
        font=\normalsize
    },
]

\nextgroupplot[title={High overlap}]

\addplot[black, thick]
{1/sqrt(2*pi) * exp(-(x+0.8)^2/2)};

\addplot[black, dashed, thick]
{1/sqrt(2*pi) * exp(-(x-0.8)^2/2)};

\addplot[name path=gm1, red, thick]
{1/sqrt(2*pi) * exp(-(((x+0.8)^2+(x-0.8)^2)/4))};

\path[name path=axis1] (axis cs:-5,0) -- (axis cs:5,0);
\addplot[red, opacity=0.18]
fill between[of=gm1 and axis1];

\nextgroupplot[title={Low overlap}]

\addplot[black, thick]
{1/sqrt(2*pi) * exp(-(x+2.2)^2/2)};

\addplot[black, dashed, thick]
{1/sqrt(2*pi) * exp(-(x-2.2)^2/2)};

\addplot[name path=gm2, red, thick]
{1/sqrt(2*pi) * exp(-(((x+2.2)^2+(x-2.2)^2)/4))};

\path[name path=axis2] (axis cs:-5,0) -- (axis cs:5,0);
\addplot[red, opacity=0.18]
fill between[of=gm2 and axis2];

\end{groupplot}

\begin{scope}[shift={($(group c2r1.east)+(0.2cm,0.7cm)$)}]
    \draw[black, thick] (0,0) -- (0.55,0);
    \node[anchor=west, font=\scriptsize] at (0.68,0) {$f_H$};

    \draw[black, dashed, thick] (0,-0.38) -- (0.55,-0.38);
    \node[anchor=west, font=\scriptsize] at (0.68,-0.38) {$f_L$};

    \draw[red, thick] (0,-0.76) -- (0.55,-0.76);
    \node[anchor=west, font=\scriptsize] at (0.68,-0.76) {$\sqrt{f_Hf_L}$};
\end{scope}

\end{tikzpicture}

\caption{The solid and dashed black curves show the signal densities under states
\(H\) and \(L\), while the red curve is their pointwise geometric mean
\(\sqrt{f_Hf_L}\). The shaded area is
\(\int_{\mathcal{S}} \sqrt{f_H(x)f_L(x)}\,d\nu(x)=e^{-r_1}\), so greater overlap corresponds to a smaller
autarky learning rate \(r_1\).}
\label{fig:geometric-mean-overlap}
\end{figure}

The midpoint distribution is built from the pointwise geometric mean $\sqrt{f_Hf_L}$, which captures how much the two signal distributions overlap. Under symmetry (Lemma~\ref{lem:r1}), 
$$r_1 = -\log\int_{\mathcal{S}} \sqrt{f_H(x) f_L(x)} d\nu(x).$$
In statistics, this expression is known as the Bhattacharyya distance between two signal distributions \citep{bhattacharyya1943measure}. Thus,  the total mass of their overlap determines the autarky learning rate (see Figure~\ref{fig:geometric-mean-overlap}).

Rearranging gives $$f_M(s) = \exp(r_1)\sqrt{f_H(s)f_L(s)}.$$

We use $\mathbb{P}_M$ only as a change of measure in the proof. Rewriting the probability of agent  $i$'s bad signal histories under $\mathbb{P}_M$ allows us to factor out exactly the autarky term $\exp(-r_1t)$. Applying this for each fixed action history and summing over them gives (see Lemma~\ref{lem:bound-two-terms})
$$\mathbb{P}_H\left(L_i(t) + R_i^{}(a^{t-1})<0\right) \leq \exp(-r_1t)\sum_{a^{t-1}}\mathbb{P}_M(\mathcal{S}_i(a^{t-1}))\prod_{j\neq i}\sqrt{\mathbb{P}_H(\mathcal{S}_j(a^{t-1}))\mathbb{P}_L(\mathcal{S}_j(a^{t-1}))}.$$

Thus the autarky rate has been separated out. What remains is to capture the informational value of others' actions. If these actions help learning, then histories that are plausible under $H$ should become increasingly implausible under $L$, and vice versa. We formalize this by introducing two auxiliary distributions over action histories and show that their overlap decays exponentially.




Define $$q_H(a^{t-1}) = \mathbb{P}_M(\mathcal{S}_i(a^{t-1}))\prod_{j\neq i}\mathbb{P}_H( \mathcal{S}_j(a^{t-1})),$$
and similarly $$q_L(a^{t-1}) = \mathbb{P}_M(\mathcal{S}_i(a^{t-1}))\prod_{j\neq i}\mathbb{P}_L( \mathcal{S}_j(a^{t-1})).$$
These are distributions over action histories in which agent $i$'s signals are drawn from the midpoint distribution in both cases, while all other agents receive signals from $\mathbb{P}_H$ under $q_H$ and from $\mathbb{P}_L$ under $q_L$. The point of this construction is to isolate the information coming from the other agents. Since agent $i$'s signals have the same distribution under $q_H$ and $q_L$, they do not contribute to the separation between the two distributions over action histories. Therefore, any such separation must come from the other agents' signals and the actions they generate.

With this notation, the previous bound can be rewritten as $$\mathbb{P}_H\left(L_i(t) + R_i^{}(a^{t-1})<0\right) \leq\exp(-r_1t)\sum_{a^{t-1}} \sqrt{q_H(a^{t-1})q_L(a^{t-1})},$$
so that the last term again captures the overlap between the two distributions over action histories.

To bound this overlap, we consider the last actions of all agents other than $i$. For each subset $J\subseteq \{1, \ldots, n\}\setminus\{i\}$, consider histories in which exactly agents in $J$ choose action $a_H$ in period $t-1$. Thus, under $q_H$, all agents outside $J$ make mistakes, while under $q_L$, all agents in $J$ make mistakes. Applying Cauchy-Schwarz to the histories corresponding to each $J$ gives 
\begin{align*}&\sum_{a^{t-1}} \sqrt{q_H(a^{t-1})q_L(a^{t-1})}\leq \sum_J\sqrt{
q_H\left(\bigcap_{j\notin J\cup\{i\}}
\{a_{j,t-1}\neq a_H\}\right)
q_L\left(\bigcap_{j\in J}
\{a_{j,t-1}\neq a_L\}\right)
}.
\end{align*}

The remaining step is to show that the right-hand side is exponentially small. Intuitively, $q_H$ and $q_L$ concentrate on very different sets of action histories. Under $q_H$, agents' last actions are increasingly likely to be $a_H$, while under $q_L$, they are likely to be $a_L$. We establish this by bounding, under both auxiliary distributions, the probability of simultaneous mistakes by any $m$ agents. To obtain this bound, we use a change of measure to control the private and social evidence required for all these agents to make mistakes. Optimizing the bound gives constants $\eta_m>0$ such that the probability of simultaneous mistakes is bounded above by $C\exp(-\eta_m(t-1))$; moreover, we show that these constants are strictly increasing in $m$ (Proposition~\ref{prop:eta-n}).

Consequently, for $|J| = m$, the corresponding term in the sum is bounded above by $$C'\exp\left(-\frac{\eta_m + \eta_{n-1-m}}{2}(t-1)\right).$$

We then show that the sum $\eta_m + \eta_{n-1-m}$ is at least $\eta_{n-1}$ (see Lemma~\ref{lem:overlap}). Hence, the overlap decreases exponentially at rate at least $\eta_{n-1}/2$, giving $$r_n \geq r_1 + \frac{\eta_{n-1}}{2} > r_1.$$

Moreover, the constants $\eta_m$ are strictly increasing, so our guarantees on the improvement in learning rates increase with group size.

\subsection{Quantitative Improvement of Learning Rate under Gaussian Signals}
Having established that group learning is strictly faster than individual learning, we now turn to the magnitude of this improvement. We do not characterize the exact improvement, but for particular signal distributions we can obtain explicit guarantees. We begin with Gaussian signals. In this case, observing at least one other agent increases the learning rate by at least 20.8\%, and the guaranteed improvement increases with group size.

\begin{proposition}\label{prop:gaussian}
Suppose that signals are Gaussian with different means and a common
variance under the two states. Then, for every $n\geq 2$,
$$
\frac{r_n}{r_1}
\geq \frac32-\frac{n^2+n+1}{n(n+1)(n+2)}
\geq \frac{29}{24}\approx 1.208.
$$
As $n\to\infty$, the guaranteed improvement approaches 50\%.
\end{proposition}

\begin{figure}
    \centering
    \includegraphics[width=0.8\linewidth]{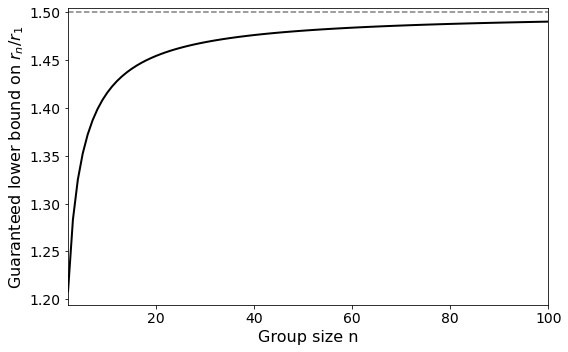}
    \caption{Guaranteed learning-rate ratio $r_n/r_1$ under group learning relative to autarky for Gaussian signals, as a function of group size $n$. The guaranteed improvement increases from 20.8\% for $n=2$ toward 50\% as $n\to\infty$.}
    \label{fig:improvement_in_n}
\end{figure}

\begin{figure}[t]
    \centering
    \includegraphics[scale=0.7]{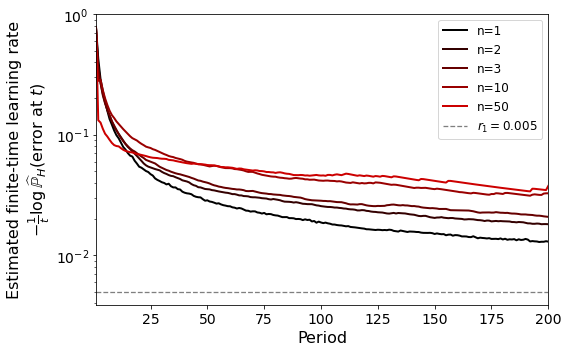}
   \caption{Finite-time learning rate estimates. The figure plots
$-\frac{1}{t}\log \widehat{\mathbb{P}}_H(L_i(t)+R_i(a^{t-1})<0)$,
where the probability of incorrectly identifying the state is estimated by simulations for periods
$t=1,\ldots,200$. Signals are normally distributed with
$\mathcal{N}(1,100)$ under $H$ and $\mathcal{N}(-1,100)$ under $L$.
The curves correspond to different group sizes
$n\in\{1,2,3,10,50\}$.}
    \label{fig:normal}
\end{figure}

The guaranteed improvement is substantial and increases with group size (see Figure~\ref{fig:improvement_in_n}). However, this does not imply that the actual learning rates are increasing in $n$. Nevertheless, our simulations (see Figure~\ref{fig:normal}) suggest that the learning rate may increase with $n$. At the same time, this improvement is bounded. \cite{harel2021rational} show that, with Gaussian signals, a group of any size in which agents observe their own private signals and others' past actions learns more slowly than four agents who directly observe each other's private signals. Since the latter learn at rate $4r_1$, this implies $r_n<4r_1$ for every $n$.

\subsection{Quantitative Improvement of Learning Rate under Binary Signals}

We also analyze improvement guarantees under binary signals.
Suppose signals have precision $p>1/2$, i.e. for all $i$ and $t$,
$s_{i,t}\in\{H,L\}$ and
$$
\mathbb{P}_H(s_{i,t}=H)=\mathbb{P}_L(s_{i,t}=L)=p.
$$

The following proposition gives an explicit lower bound that depends
on both signal precision and group size.

\begin{proposition}\label{prop:binary}
Suppose that signals are binary with precision $p>1/2$.
Then, for every $n\geq2$,
\begin{align*}
r_n\geq {}&\frac{r_1}{2}
-\frac{n+1}{4n}\log g\left(\frac{1}{n+1}\right)-\frac{(n-1)(n+2)}{4n}
\log g\left(\frac{1}{n+2}\right),
\end{align*}
where
$$
g(\lambda)=p^{1-\lambda}(1-p)^\lambda
+(1-p)^{1-\lambda}p^\lambda.
$$
\end{proposition}

\begin{figure}[t]
    \centering
    \includegraphics[scale=0.7]{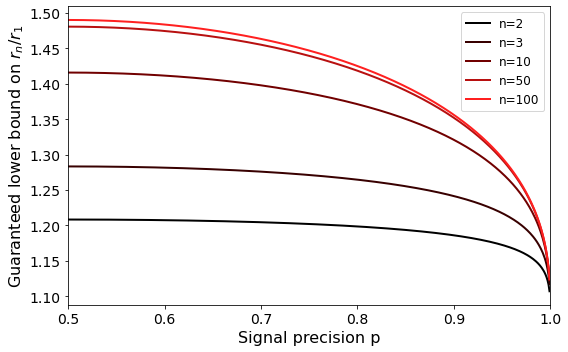}
    \caption{Guaranteed learning-rate ratio $r_n/r_1$ under group learning
relative to autarky, as a function of binary signal precision $p$,
for different group sizes $n$. The guarantee increases with group size.
As $p\to 1/2$, the guaranteed proportional improvements approach
20.8\% for $n=2$, 41.6\% for $n=10$, and
49.0\% for $n=100$. As $n\to\infty$, the weak-signal guarantee
approaches 50\%.}
    \label{fig:binary-guarantees}
\end{figure}

As binary signals become arbitrarily uninformative, the bound
approaches the corresponding Gaussian guarantee.

\begin{proposition}
    \label{prop:binary_uninformative}
Suppose that signals are binary with precision $p>1/2$. Then, for every
$n\geq2$, 
$$
\liminf_{p\to1/2}\frac{r_n}{r_1}
\geq \frac32-\frac{n^2+n+1}{n(n+1)(n+2)}
\geq\frac{29}{24}\approx1.208.
$$
As $n\to\infty$, the guaranteed improvement for arbitrarily weak signals approaches 50\%.
\end{proposition}

Figure~\ref{fig:binary-guarantees} illustrates how the guaranteed learning-rate
ratio $r_n/r_1$ varies with the signal precision $p$ across different group sizes $n$. The guarantee increases with group
size and decreases with signal precision. As $p\to1/2$, it approaches
the Gaussian bound for each $n$, with the guaranteed improvement
increasing from 20.8\% for $n=2$ toward 50\% as $n$ grows.

Although we do not show that the true ratio $r_n/r_1$ is decreasing
in $p$, this pattern suggests that such a negative relation may
also arise for the actual learning rates. Intuitively, when private
signals are more precise, individual learning is already very fast,
leaving less room for additional gains from observing others' actions. 

\section{Improvement of Learning Rates on Networks}
So far, we have assumed that under group learning every agent observes the past actions of every other agent. This assumption may seem too restrictive. In many settings, agents learn from different subsets of people, e.g. from close friends, friends of friends, or a small number of particularly influential agents. These groups may also differ across agents. We therefore ask whether the improvement over autarky continues to hold when social information is transmitted through a network.

We endow the set of agents $N$ with an undirected social network $G= (N, E)$. We say that $i$ and $j$ are neighbors if $(i, j)\in E$. Let $N(i) = \{j: j\neq i \text{ and }(i, j)\in E\}$ denote the set of $i$'s neighbors. The network describes social proximity, but we allow the actual observation structure to be more flexible. For each agent $i$, let $O(i)$ denote the set of agents whose actions $i$ observes, including $i$ himself. Let $k_i=|O(i)|-1$ denote the number of other agents whose
actions $i$ observes. For example, $O(i)$ may contain only $i$'s immediate neighbors, all agents within some distance from $i$, or particular distant agents whose actions $i$ follows. Also, we do not require the observation to be symmetric, i.e. if $i$ observes the action of $j$, agent $j$ need not observe the action of $i$.

We assume that the observation sets are fixed over time and are common knowledge. Intuitively, this allows agents to correctly interpret observed actions, i.e. to learn from $j$'s action, agent $i$ must know what information $j$ observes
. Since $j$'s action may itself depend on the actions  he observes, agents must know the observation structure more generally. 

We establish an analogous result: even under this partial and heterogeneous observation structure, social learning strictly improves the asymptotic learning rate relative to autarky, with guarantees increasing in the number of observed agents.

\begin{theorem}\label{thm:network} Suppose that signals are symmetric. Fix the observation sets
$O(i)$ and let them be common knowledge. Let $r^i$ denote
agent $i$'s learning rate. Then, there exists a strictly increasing
sequence of positive constants $(\widetilde\eta_m)_{m\geq1}$
such that, for every agent $i$ with $k_i\geq1$,
$$
r^i\geq r_1+\frac{\widetilde\eta_{k_i}}{2}>r_1.
$$
\end{theorem}

Thus, agents do not need to observe everyone to improve their learning rate. Observing the actions of even one other agent is sufficient. The complete-observation setting corresponds to the special case $O(i) = N$ for every $i$.

The proof follows a similar argument as for complete observation. The main difference is that  agent $i$'s observed history of actions, which we denote by $\omega_i^{t-1} = a^{t-1}_{O(i)}$, may now be consistent with many full action histories because $i$ does not observe everyone. We therefore work with the set of all signal histories consistent with what $i$ actually observes. The midpoint argument continues to separate the contribution of $i$'s own signals from social information. The remaining argument bounds the probability of simultaneous mistakes by the agents observed by $i$, allowing us to obtain stronger guarantees as the number of observed agents increases.

A particularly natural case is when agents observe only the actions of their direct neighbors in the network. Let $d_i = |N(i)|$ denote the number of neighbors of agent $i$.  Theorem~\ref{thm:network} immediately gives the following corollary. 

\begin{corollary}
    Suppose that signals are symmetric. Also, suppose that each
agent $i$ observes only his own past actions and those of
his neighbors, i.e. $O(i)=N(i)\cup\{i\}$. Then, for every
agent $i$ with $d_i\geq1$,
$$
r^i\geq r_1+\frac{\widetilde\eta_{d_i}}{2}>r_1.
$$
\end{corollary}

In particular, if the network has no isolated agents, every agent learns strictly faster than under autarky. 

The results show that the precise flow of social information is not essential for the strict improvement of learning over autarky. Different agents may observe completely different action histories. For example, on a cycle, each agent may observe only the action of the preceding agent. Information then propagates indirectly: an observed action reflects both that agent's private signals and the actions he has observed in the past. What matters is that the observed action is generated using additional streams of private information beyond the agent's own signals. Over time, this is enough to generate a strictly higher learning rate, and the corresponding guarantee becomes larger as the observation set expands.

A natural next question is how the observation sets affect the magnitude of this improvement. Our bounds increase with the number of observed agents, but we do not establish that the actual learning rates are increasing. The structure of observation sets may also affect how information is aggregated over time, even when their size remains constant. Understanding these effects is an interesting direction for future work.

\section{Conclusion}

In this paper, we show that learning in groups improves the asymptotic rate of learning, both when agents observe everyone else’s past actions and when observation is restricted by a network. Moreover, we establish lower bounds on this improvement that increase with group size and, on networks, with the number of observed agents. Whether the actual learning rates are monotone remains open. Our simulations suggest that larger groups learn faster, although we do not establish this formally. Comparing two different group sizes is harder because adding an agent changes everyone’s actions and therefore the history observed by the whole group. Establishing tighter bounds or monotonicity may require a more careful argument that makes use of the full action history, rather than only the most recent actions as in our current approach.  

If monotonicity fails, it would instead be interesting to characterize the optimal group size and how it depends on the signal distribution. The question of monotonicity is perhaps even more relevant on networks. When agents observe only their neighbors’ actions, do denser networks lead to higher asymptotic rates?

Beyond group size, it would be useful to relax our symmetry assumption, which requires the signal distributions across states to be symmetric relabelings of one another. Even though it is a natural condition, it would be valuable to know whether the result holds more generally; our current proof heavily relies on this assumption.

\bibliography{refs}

\appendix
\section{Proofs}
\subsection{Proof of Theorem~\ref{thm:rn>r1}}\label{app:thm-main}

We closely follow the structure of the proof outline introduced in Section~\ref{sec:group-learning-faster-general-thm}. Firstly, we establish several lemmas.

The following lemma gives a useful characterization of the autarky learning rate. The key ingredient is the symmetry of the signal structure. The expression for $r_1$ is based on the geometric mean of signal distributions, which captures how much the two distributions overlap.

\begin{lemma}\label{lem:r1} Suppose that signals are symmetric. 
The autarky learning rate can be represented as $$r_1 = - \log \int_{\mathcal{S}} \sqrt{f_H(s) f_L(s)}d\nu(s).$$ 
\end{lemma}

\begin{proof}[Proof of Lemma~\ref{lem:r1}] Recall that $$ r_1 = \sup_{\lambda\in [0,1]} \left(-\log \mathbb{E}_H[\exp(-\lambda l(s))]\right),$$
where $l(s)$ denotes the log-likelihood ratio of signal $s$, i.e. $l(s) = \log (f_H(s)/f_L(s))$. Define $$g(\lambda) = \mathbb{E}_H[\exp(-\lambda l(s))] =\int_{\mathcal{S}}f_H(s) \left( \frac{f_H(s)}{f_L(s)}\right)^{-\lambda}d\nu(s) =  \int_{\mathcal{S}}f_H(s)^{1-\lambda} f_L(s)^{\lambda}d\nu(s).$$
Then, by H\"older's inequality, $-\log g(\lambda)$ is concave.

Recall that $T$ is a measure-preserving involution of signal space. The symmetry assumption then implies $g(\lambda) = g(1-\lambda)$. Indeed, $f_H(s) = f_L(T(s))$ and $f_L(s) = f_H(T(s))$. Since $T$ is measure-preserving, changing variables $s = T(x)$ gives 
\begin{align*}
    g(\lambda) &= \int_{\mathcal{S}}f_H(s)^{1-\lambda} f_L(s)^{\lambda}d\nu(s) \\ & =\int_{\mathcal{S}}f_H(T(x))^{1-\lambda} f_L(T(x))^{\lambda}d\nu(x) \\ & =\int_{\mathcal{S}}f_L(x)^{1-\lambda} f_H(x)^{\lambda}d\nu(x) \\& =g(1-\lambda).
\end{align*}

Since $-\log g(\lambda)$ is concave and symmetric around $\lambda = 1/2$, its maximum is attained at $\lambda = 1/2$. Then, 
$$g(1/2) = \int_{\mathcal{S}} \sqrt{f_H(s) f_L(s)}d\nu(s).$$

Substituting this into the expression for $r_1$ proves the lemma.
    
\end{proof}

The next lemma gives the key bound on the probability of an error under group learning. We express this probability as the autarky term multiplied by a sum over possible action histories.

\begin{lemma}\label{lem:bound-two-terms} Suppose that signals are symmetric. Then for every $t\geq 2$,
    $$\mathbb{P}_H\left(L_i(t) + R_i^{}(a^{t-1})<0\right) \leq \exp(-r_1t)\sum_{a^{t-1}}\mathbb{P}_M(\mathcal{S}_i(a^{t-1}))\prod_{j\neq i}\sqrt{\mathbb{P}_H(\mathcal{S}_j(a^{t-1}))\mathbb{P}_L(\mathcal{S}_j(a^{t-1}))}.$$
\end{lemma}

\begin{proof}[Proof of Lemma~\ref{lem:bound-two-terms}]

We first rewrite the probability of an error in terms of bad signal histories. Recall that, for a fixed action history $a^{t-1}$, under state $H$, we have $$\mathcal{B}_i^H\left(a^{t-1}\right) = \left\{s_i^t: s_i^{t-1}\in \mathcal{S}_i(a^{t-1}), L_i(t) + R_i^{}(a^{t-1})<0\right\}.$$

Thus, for a fixed history $a^{t-1}$, independence across agents gives
\begin{align}\mathbb{P}_H\left(L_i(t) + R_i^{}(a^{t-1})<0, a^{t-1}\right) = \mathbb{P}_H\left(\mathcal{B}_i^H\left(a^{t-1}\right)\right)\prod_{j\neq i}\mathbb{P}_H\left( \mathcal{S}_j\left(a^{t-1}\right)\right). \label{eq:prob-error}\end{align}

We now bound $\mathbb{P}_H\left(\mathcal{B}_i^H\left(a^{t-1}\right)\right)$. By Lemma~\ref{lem:r1}  and the definition of $f_M$, we get $$f_M(s) = \exp(r_1)\sqrt{f_H(s)f_L(s)}.$$

Combining this with $l(s) = \log(f_H(s)/f_L(s))$, gives $$f_H(s) =\exp(-r_1) \exp\left(\frac{l(s)}{2}\right) f_M(s),$$ 

Multiplying this identity over the $t$ signals received by agent $i$ gives 
\begin{align}
    \prod_{k=1}^tf_H(s_{i,k}) =\exp(-r_1t) \exp\left(\frac{L_i(t)}{2}\right)\prod_{k=1}^t f_M(s_{i,k}). \label{eq:identity}
\end{align}

On bad histories $\mathcal{B}_i^H\left(a^{t-1}\right)$, we have  \begin{align}\exp\left(\frac{L_i(t)}{2}\right)\leq \exp\left(-\frac{R_i^{}(a^{t-1})}{2}\right). \label{eq:bad-hist} \end{align} 

Integrating the identity in \eqref{eq:identity} over $\mathcal{B}_i^H\left(a^{t-1}\right)$ and applying the bound in \eqref{eq:bad-hist} gives 
\begin{align}\mathbb{P}_H\left(\mathcal{B}_i^H\left(a^{t-1}\right)\right)\leq \exp(-r_1t)\exp\left(-\frac{R_i^{}(a^{t-1})}{2}\right)\mathbb{P}_M\left(\mathcal{S}_i\left(a^{t-1}\right)\right). \label{eq:bad-bound} \end{align}

Recall that social log-likelihood ratio equals $$R_i(a^{t-1})=\log\frac{\mathbb{P}_H\left(\prod_{j\neq i} \mathcal{S}_j(a^{t-1})\right)}{\mathbb{P}_L\left(\prod_{j\neq i} \mathcal{S}_j(a^{t-1})\right)}.$$

Substituting this expression and the bound \eqref{eq:bad-bound} into \eqref{eq:prob-error}, we obtain \begin{align*}\mathbb{P}_H\left(L_i(t) + R_i^{}(a^{t-1})<0, a^{t-1}\right) &\leq \exp(-r_1t)\mathbb{P}_M(\mathcal{S}_i(a^{t-1}))\\ &\cdot  \prod_{j\neq i}\sqrt{\mathbb{P}_H(\mathcal{S}_j(a^{t-1}))\mathbb{P}_L(\mathcal{S}_j(a^{t-1}))}.\end{align*}

Summing over histories $a^{t-1}$ proves the lemma.
\end{proof}

 Lemma~\ref{lem:bound-two-terms} factors out the autarky term $\exp(-r_1t)$. We now analyze the remaining term. Recall the two auxiliary distributions

$$q_H(a^{t-1}) = \mathbb{P}_M(\mathcal{S}_i(a^{t-1}))\prod_{j\neq i}\mathbb{P}_H( \mathcal{S}_j(a^{t-1})),$$
and $$q_L(a^{t-1}) = \mathbb{P}_M(\mathcal{S}_i(a^{t-1}))\prod_{j\neq i}\mathbb{P}_L( \mathcal{S}_j(a^{t-1})).$$

With this notation, Lemma~\ref{lem:bound-two-terms} gives
$$\mathbb{P}_H\left(L_i(t) + R_i^{}(a^{t-1})<0\right) \leq\exp(-r_1t)\sum_{a^{t-1}} \sqrt{q_H(a^{t-1})q_L(a^{t-1})}.$$

To control this sum, we use the last-period actions of all agents other than $i$. We first show that, for any given subset of $m$ agents, the probability that they simultaneously choose incorrectly is exponentially small under the auxiliary distributions. We denote the corresponding exponent by $\eta_m$. We later show that $\eta_m$ is strictly increasing in $m$, which yields stronger bounds as more agents' actions are considered.

\begin{proposition}\label{prop:eta-n}

Suppose that signals are symmetric. For every $n\geq 2$ and every nonempty subset
$J\subseteq\{1,\ldots,n\}\setminus\{i\}$, with $|J|=m$,
there exist $C<\infty$ and $\eta_m>0$ such that
$$
q_H\left(\bigcap_{j\in J}\{a_{j,t-1}\neq a_H\}\right)
\leq C\exp(-\eta_m(t-1)),
$$
and
$$
q_L\left(\bigcap_{j\in J}\{a_{j,t-1}\neq a_L\}\right)
\leq C\exp(-\eta_m(t-1)).
$$
\end{proposition}

\begin{proof}[Proof of Proposition~\ref{prop:eta-n}]
Since the set of actions $A$ is finite and $a_H$ is uniquely optimal
in state $H$, there exists a threshold $K<\infty$ such that
$$
\{a_{j,\tau}\neq a_H\}
\subseteq
\{L_j(\tau)+R_j(a^{\tau-1})\leq K\}.
$$

Set $\tau=t-1$ and fix $J$ with $|J|=m$.

We first bound the probability of simultaneous
mistakes under $q_H$. For every fixed action history $a^{\tau-1}$, the private signals of
different agents are independent under $q_H$. Recall that agent $i$'s
signals follow $\mathbb{P}_M$, while all other agents' signals follow
$\mathbb{P}_H$. Thus,
\begin{align*}
q_H\left(\bigcap_{j\in J}\{a_{j,\tau}\neq a_H\}\right)
&\leq \sum_{a^{\tau-1}}\mathbb{P}_M( \mathcal{S}_i(a^{\tau-1}))
\prod_{k\notin J\cup\{i\}}\mathbb{P}_H( \mathcal{S}_k(a^{\tau-1}))\\
&\quad\cdot\prod_{j\in J}
\mathbb{P}_H\left(
s_j^{\tau-1}\in  \mathcal{S}_j(a^{\tau-1}),
L_j(\tau)+R_j(a^{\tau-1})\leq K
\right).
\end{align*}

Fix $\lambda \in [0, 1/(2m)]$ to ensure that the expressions below are well defined. By exponential Markov inequality,
\begin{align*}
&\mathbb{P}_H\left(
s_j^{\tau-1}\in  \mathcal{S}_j(a^{\tau-1}),
L_j(\tau)+R_j(a^{\tau-1})\leq K
\right)\\
&\leq \exp\left(\lambda K-\lambda R_j(a^{\tau-1})\right)
\mathbb{E}_H\left[
e^{-\lambda L_j(\tau)}
\mathbf{1}_{\{s_j^{\tau-1}\in  \mathcal{S}_j(a^{\tau-1})\}}
\right].
\end{align*}

Recall that $
g(\lambda)=\int_{\mathcal{S}}f_H(s)^{1-\lambda}f_L(s)^\lambda d\nu(s).
$
For $\lambda\in[0,1]$, define $\mathbb{P}_\lambda$ as the distribution
with density
$$
f_\lambda(s)=\frac{f_H(s)^{1-\lambda}f_L(s)^\lambda}{g(\lambda)}.
$$
In particular, $\mathbb{P}_0=\mathbb{P}_H$,
$\mathbb{P}_1=\mathbb{P}_L$, and $\mathbb{P}_{1/2}=\mathbb{P}_M$. It follows that 
$$
f_H(s)\exp(-\lambda l(s))=g(\lambda)f_\lambda(s).
$$

Since signals are independent across periods, this implies
\begin{align*}
\mathbb{E}_H\left[
\exp(-\lambda L_j(\tau))
\mathbf{1}_{\{s_j^{\tau-1}\in  \mathcal{S}_j(a^{\tau-1})\}}
\right] &=g(\lambda)^\tau
\int_{\substack{s_j^{\tau-1}\in  \mathcal{S}_j(a^{\tau-1})}}
\prod_{k=1}^{\tau}f_\lambda(s_{j,k})\,d\nu^\tau\\&=g(\lambda)^\tau\mathbb{P}_\lambda( \mathcal{S}_j(a^{\tau-1})).
\end{align*}

Substituting these bounds into the first inequality and expanding the sum of the social log-likelihood ratios as
$\sum_{j\in J}R_j(a^{\tau-1})
=
\sum_{j\in J}\sum_{k\neq j}
\log\left(
(\mathbb{P}_H(S_k(a^{\tau-1})))/
(\mathbb{P}_L(S_k(a^{\tau-1})))
\right)$ gives
\begin{align} \notag
q_H\left(\bigcap_{j\in J}\{a_{j,\tau}\neq a_H\}\right)
&\leq \exp(m\lambda K)g(\lambda)^{m\tau}
\sum_{a^{\tau-1}}\mathbb{P}_M( \mathcal{S}_i(a^{\tau-1}))
\prod_{j\in J}\mathbb{P}_\lambda( \mathcal{S}_j(a^{\tau-1}))\\ \notag
&\quad\cdot\prod_{k\notin J\cup\{i\}}
\mathbb{P}_H( \mathcal{S}_k(a^{\tau-1}))
\exp\left(-\lambda\sum_{j\in J}R_j(a^{\tau-1})\right)\\ \notag
&=\exp(m\lambda K)g(\lambda)^{m\tau}
\sum_{a^{\tau-1}}
\mathbb{P}_M( \mathcal{S}_i(a^{\tau-1}))
\left(\frac{\mathbb{P}_L( \mathcal{S}_i(a^{\tau-1}))}
{\mathbb{P}_H( \mathcal{S}_i(a^{\tau-1}))}\right)^{m\lambda}\\ \notag
&\quad\cdot\prod_{j\in J}
\mathbb{P}_\lambda( \mathcal{S}_j(a^{\tau-1}))
\left(\frac{\mathbb{P}_L( \mathcal{S}_j(a^{\tau-1}))}
{\mathbb{P}_H( \mathcal{S}_j(a^{\tau-1}))}\right)^{(m-1)\lambda}\\ 
&\quad\cdot\prod_{k\notin J\cup\{i\}}
\mathbb{P}_H( \mathcal{S}_k(a^{\tau-1}))^{1-m\lambda}
\mathbb{P}_L( \mathcal{S}_k(a^{\tau-1}))^{m\lambda}. \label{eq:qh-intersection}
\end{align}

We next bound
$\mathbb{P}_M( \mathcal{S}_i(a^{\tau-1}))$ and $\mathbb{P}_\lambda( \mathcal{S}_j(a^{\tau-1}))$ in order to cancel the powers
of $\mathbb{P}_H$ appearing in the denominators of \eqref{eq:qh-intersection}. By the definition of $f_\lambda$, we have
\begin{align*}
&f_H(s)^{m\lambda}
f_{\frac{1}{2(1-m\lambda)}}(s)^{1-m\lambda}=\frac{g(1/2)}
{g\left(\frac{1}{2(1-m\lambda)}\right)^{1-m\lambda}}f_M(s),
\end{align*}
and similarly,
\begin{align*}
&f_H(s)^{(m-1)\lambda}
f_{\frac{\lambda}{1-(m-1)\lambda}}(s)^{1-(m-1)\lambda}=\frac{g(\lambda)}
{g\left(\frac{\lambda}{1-(m-1)\lambda}\right)^{1-(m-1)\lambda}}
f_\lambda(s).
\end{align*}

Multiplying these identities over $\tau-1$ periods, integrating over
any event $S$, and applying H\"older's inequality, we obtain
\begin{align*}
\mathbb{P}_M(S)
&\leq
\left(
\frac{g\left(\frac{1}{2(1-m\lambda)}\right)^{1-m\lambda}}
{g(1/2)}
\right)^{\tau-1}\quad\cdot \mathbb{P}_H(S)^{m\lambda}
\mathbb{P}_{\frac{1}{2(1-m\lambda)}}(S)^{1-m\lambda},
\end{align*}
and
\begin{align*}
\mathbb{P}_\lambda(S)
&\leq
\left(
\frac{g\left(\frac{\lambda}{1-(m-1)\lambda}\right)^{1-(m-1)\lambda}}
{g(\lambda)}
\right)^{\tau-1}\quad\cdot \mathbb{P}_H(S)^{(m-1)\lambda}
\mathbb{P}_{\frac{\lambda}{1-(m-1)\lambda}}(S)^{1-(m-1)\lambda}.
\end{align*}

Substituting the  bounds into \eqref{eq:qh-intersection},
we obtain that
$q_H\left(\bigcap_{j\in J}\{a_{j,\tau}\neq a_H\}\right)$
is bounded above by
\begin{align*} &\exp(m\lambda K)g(\lambda)^m
\left[
\frac{
g\left(\frac{1}{2(1-m\lambda)}\right)^{1-m\lambda}
g\left(\frac{\lambda}{1-(m-1)\lambda}\right)^{m(1-(m-1)\lambda)}
}{g(1/2)}
\right]^{\tau-1}\\
&\quad\cdot\sum_{a^{\tau-1}}
\mathbb{P}_{\frac{1}{2(1-m\lambda)}}( \mathcal{S}_i)^{1-m\lambda}
\mathbb{P}_L( \mathcal{S}_i)^{m\lambda}
\prod_{j\in J}
\mathbb{P}_{\frac{\lambda}{1-(m-1)\lambda}}( \mathcal{S}_j)^{1-(m-1)\lambda}
\mathbb{P}_L( \mathcal{S}_j)^{(m-1)\lambda}\\
&\quad\cdot\prod_{k\notin J\cup\{i\}}
\mathbb{P}_H( \mathcal{S}_k)^{1-m\lambda}
\mathbb{P}_L( \mathcal{S}_k)^{m\lambda},
\end{align*}
where, for ease of notation, we write $\mathcal{S}_\ell=\mathcal{S}_\ell(a^{\tau-1})$ for every agent $\ell$.

Now, for any probability distributions $P,Q$ and $w\in[0,1]$,
the weighted arithmetic-geometric mean inequality gives
$$
P(S)^wQ(S)^{1-w}\leq wP(S)+(1-w)Q(S).
$$
Applying this inequality to each factor in the sum, we obtain
a sum of probabilities under a product of mixture distributions.
Since the sets $\left\{\prod_k  \mathcal{S}_k(a^{\tau-1})\right\}_{a^{\tau-1}}$ partition the joint
signal-history space, this sum equals $1$.

Hence, using $g(1/2)=\exp(-r_1)$ and simplifying,  we get that
$q_H\left(\bigcap_{j\in J}\{a_{j,\tau}\neq a_H\}\right)$
is bounded above by
\begin{align*}
&\exp(m\lambda K)g(\lambda)^m 
\\ &\cdot 
\exp\Bigg((\tau-1)\Bigg[
r_1+(1-m\lambda)\log g\left(\frac{1}{2(1-m\lambda)}\right)
+m(1-(m-1)\lambda)
\log g\left(\frac{\lambda}{1-(m-1)\lambda}\right)
\Bigg]\Bigg).\end{align*}

To obtain the largest possible exponent, we optimize the bound over
$\lambda\in[0,1/(2m)]$,
\begin{align*}
\eta_m=\max_{0\leq\lambda\leq1/(2m)}\Bigg\{
&-r_1-(1-m\lambda)\log g\left(\frac{1}{2(1-m\lambda)}\right)\\
&-m(1-(m-1)\lambda)
\log g\left(\frac{\lambda}{1-(m-1)\lambda}\right)
\Bigg\}.
\end{align*}

We now show that $\eta_m>0$. The expression inside the maximum
equals zero at $\lambda=0$, and its derivative at zero is
$m(\mathbb{E}_H[l]-r_1)$, where we use $g'(1/2)=0$ by signal symmetry as well as the facts $g(0) = 1$, $g'(0) = -\mathbb{E}_H[l]$ and $g(1/2) = \exp(-r_1)$.
By Lemma~\ref{lem:r1},
$\exp(-r_1)=\mathbb{E}_H[\exp(-l/2)]$.
Since $\exp(-x/2)$ is strictly convex, Jensen's inequality gives $
\mathbb{E}_H[\exp(-l/2)]
>
\exp\left(-(\mathbb{E}_H[l])/2\right),
$ and thus
$\mathbb{E}_H[l]>2r_1$. Hence, the derivative is strictly positive,
so $\eta_m>0$.

Choosing the maximizing $\lambda$ and absorbing the
constant factor $\exp(m\lambda K + \eta_m)g(\lambda)^m$ into $C$, we obtain
$$
q_H\left(\bigcap_{j\in J}\{a_{j,t-1}\neq a_H\}\right)
\leq C\exp(-\eta_m(t-1)).
$$

Repeating the argument with states $H$ and $L$ interchanged gives the analogous bound under $q_L$ with the same exponent $\eta_m$. Taking $C$ to be the larger of the constants obtained in the two bounds, both inequalities hold with the same constant $C$. 
\end{proof}

We now use Proposition~\ref{prop:eta-n} to bound the overlap between $q_H$ and $q_L$.
The next lemma shows that considering the last-period actions of all
agents other than $i$ gives a bound in terms of $\eta_{n-1}$.

\begin{lemma}\label{lem:overlap} Suppose that signals are symmetric.
For every $n\geq 2$, there exists $C'<\infty$ such that
$$
\sum_{a^{t-1}}\sqrt{q_H(a^{t-1})q_L(a^{t-1})}
\leq C'\exp\left(-\frac{\eta_{n-1}}{2}(t-1)\right).
$$
\end{lemma}

\begin{proof}[Proof of Lemma~\ref{lem:overlap}]

We split the sum according to the last-period actions of all agents other
than $i$.

Fix $J\subseteq\{1,\ldots,n\}\setminus\{i\}$, with $|J|=m$, and
consider histories in which exactly the agents in $J$ choose $a_H$
at time $t-1$. By Cauchy-Schwarz, and since $a_H\neq a_L$, the sum over these
histories is at most
$$
\sqrt{
q_H\left(\bigcap_{j\notin J\cup\{i\}}
\{a_{j,t-1}\neq a_H\}\right)
q_L\left(\bigcap_{j\in J}
\{a_{j,t-1}\neq a_L\}\right)
}.
$$

By Proposition~\ref{prop:eta-n}, this is bounded by
$$
C\exp\left(-\frac{\eta_m+\eta_{n-1-m}}{2}(t-1)\right),
$$
where we set $\eta_0 = 0$ and let $C$ be the largest of the constants from
Proposition~\ref{prop:eta-n} over all nonempty $J$. Summing over $J$, we obtain
\begin{align*}
\sum_{a^{t-1}}\sqrt{q_H(a^{t-1})q_L(a^{t-1})} \leq C\sum_{m=0}^{n-1}\binom{n-1}{m}
\exp\left(-\frac{\eta_m+\eta_{n-1-m}}{2}(t-1)\right).
\end{align*}

We now show that
$$
\eta_m+\eta_{n-1-m}\geq\eta_{n-1}.
$$

To prove this inequality, fix $\lambda>0$ attaining the maximum in the definition of $\eta_{n-1}$. This $\lambda$ is also feasible in the definition of $\eta_k$ for every $k\leq n-1$. We evaluate the expressions defining $\eta_m$ and $\eta_{n-1-m}$ at this common $\lambda$ and show that their sum is at least $\eta_{n-1}$. For this fixed $\lambda$, set $x=m\lambda$ in the expression inside the maximum defining $\eta_m$. As $m$ ranges from $0$ to $n-1$, $x$ ranges from $0$ to $(n-1)\lambda$. Denote the resulting expression by $F(x)$:
\begin{align*}
F(x)={}&-r_1-(1-x)\log g\left(\frac{1}{2(1-x)}\right)-\frac{x}{\lambda}(1+\lambda-x)
\log g\left(\frac{\lambda}{1+\lambda-x}\right).
\end{align*}

We now show that $F$ is concave. Since signals are informative, $l(s)$ is not almost surely constant under $H$, so $-\log g$ is strictly concave. Therefore, the function $y\mapsto-y\log g(c/y)$ is concave. Moreover, $g(0)=1$, so $-\log g(0)=0$; concavity then implies that $-\log g(x)/x$ is decreasing in $x$, and hence $y\mapsto-y\log g(c/y)$ is  increasing for $c>0$.
Hence, the first term of $F$ is concave.
The factor multiplying $x$ in the second term is concave and
non-increasing. Its product with $x\geq0$ is therefore also
concave, as follows by differentiation. Thus, $F$ is concave.  By concavity of $F$ and since $F(0)=0$,  $F(m\lambda)\leq\eta_m$ and $
F((n-1)\lambda)=\eta_{n-1}$,
\begin{align*}
\eta_m+\eta_{n-1-m}
\geq F(m\lambda)+F((n-1-m)\lambda)\geq F((n-1)\lambda)
=\eta_{n-1}.
\end{align*}

Substituting this into the previous bound gives
\begin{align*}
&\sum_{a^{t-1}}\sqrt{q_H(a^{t-1})q_L(a^{t-1})}\leq C\sum_{m=0}^{n-1}\binom{n-1}{m}
\exp\left(-\frac{\eta_{n-1}}{2}(t-1)\right)=C'\exp\left(-\frac{\eta_{n-1}}{2}(t-1)\right).
\end{align*}
\end{proof}

We are now ready to complete the proof of Theorem~\ref{thm:rn>r1}.
Recall that

$$
\mathbb{P}_H\left(L_i(t)+R_i(a^{t-1})<0\right)
\leq \exp(-r_1t)\sum_{a^{t-1}}
\sqrt{q_H(a^{t-1})q_L(a^{t-1})}.
$$

Therefore, by Lemma~\ref{lem:overlap}
\begin{align*}
\mathbb{P}_H\left(L_i(t)+R_i(a^{t-1})<0\right)
&\leq C'\exp\left(-r_1t-\frac{\eta_{n-1}(t-1)}{2}\right)\\
&=C'\exp\left(-\left(r_1+\frac{\eta_{n-1}}{2}\right)t+o(t)\right).
\end{align*}

Hence,
$$
r_n\geq r_1+\frac{\eta_{n-1}}{2}>r_1.
$$

We now show that $\eta_m$ is strictly increasing in $m$.
Using again the change of variables $x=m\lambda$, write
\begin{align*}
\eta_m=\max_{0\leq x\leq 1/2}\Bigg\{
&-r_1-(1-x)\log g\left(\frac{1}{2(1-x)}\right)-(m-(m-1)x)\log g\left(\frac{x}{m-(m-1)x}\right)
\Bigg\}.
\end{align*}

For fixed $x>0$, the first two terms do not depend on $m$. By the argument above, the function $y\mapsto-y\log g(x/y)$ is strictly increasing, while $m-(m-1)x$ is strictly increasing in $m$. Thus, the expression inside the maximum is strictly increasing
in $m$ for every $x>0$. Since $\eta_m>0$ and the expression
equals zero at $x=0$, its maximizer is positive.
Evaluating the expression for $\eta_{m+1}$ at this maximizer
therefore gives
$\eta_{m+1}>\eta_m>0
$, completing the proof of Theorem~\ref{thm:rn>r1}.

\subsection{Proof of Proposition~\ref{prop:gaussian}}

Suppose that signals are Gaussian with the same variance $\sigma^2$
and means $\mu_H>\mu_L$, i.e.
$$
s|H\sim \mathcal{N}(\mu_H,\sigma^2),\qquad
s|L\sim \mathcal{N}(\mu_L,\sigma^2).
$$

Then, using the Gaussian densities, the log-likelihood ratio is
$$
l(s)=\log\frac{f_H(s)}{f_L(s)}
=\frac{\mu_H-\mu_L}{\sigma^2}
\left(s-\frac{\mu_H+\mu_L}{2}\right).
$$

Under state $H$, write $s=\mu_H+\sigma Z$, where $Z\sim \mathcal N(0,1)$. Substituting this into the expression for $l(s)$ gives
$$
l(s)|H\sim \mathcal{N}\left(
\frac{(\mu_H-\mu_L)^2}{2\sigma^2},
\frac{(\mu_H-\mu_L)^2}{\sigma^2}
\right).
$$

Recall that for $X\sim \mathcal{N}(\mu,v)$,
$$
\mathbb{E}[\exp(-\lambda X)]
=\exp\left(-\lambda\mu+\frac{\lambda^2v}{2}\right).
$$

Therefore,
\begin{align*}
g(\lambda)
&=\mathbb{E}_H[\exp(-\lambda l(s))]=\exp\left(
-\frac{(\mu_H-\mu_L)^2}{2\sigma^2}
\lambda(1-\lambda)\right).
\end{align*}

By Lemma~\ref{lem:r1},
$$
r_1=-\log g(1/2)
=\frac{(\mu_H-\mu_L)^2}{8\sigma^2}.
$$

Thus,
$$
g(\lambda)=\exp(-4r_1\lambda(1-\lambda)).
$$

By Theorem~\ref{thm:rn>r1},
$$
r_n\geq r_1+\frac{\eta_{n-1}}{2}.
$$

Choosing $\lambda=1/(2n)$ in the definition of $\eta_{n-1}$,
we obtain
\begin{align*}
\eta_{n-1}
&\geq -r_1
-\frac{n+1}{2n}\log g\left(\frac{n}{n+1}\right)-\frac{(n-1)(n+2)}{2n}
\log g\left(\frac{1}{n+2}\right)\\
&=r_1\left(
-1+\frac{2}{n+1}
+\frac{2(n^2-1)}{n(n+2)}
\right).
\end{align*}

Therefore,
\begin{align*}
\frac{r_n}{r_1}
&\geq \frac12+\frac{1}{n+1}
+\frac{n^2-1}{n(n+2)}=\frac32-\frac{n^2+n+1}{n(n+1)(n+2)} \geq \frac{29}{24},
\end{align*}

since $3/2-(n^2+n+1)/(n(n+1)(n+2))$ is strictly increasing in $n$, proving the result.

\subsection{Proof of Proposition~\ref{prop:binary}}

Suppose that signals are binary with precision $p>1/2$.
Then,
$$
l(H)=\log\frac{p}{1-p},
\qquad
l(L)=-\log\frac{p}{1-p}.
$$

Therefore,
\begin{align*}
g(\lambda)
&=\mathbb{E}_H[\exp(-\lambda l(s))]=p^{1-\lambda}(1-p)^\lambda
+(1-p)^{1-\lambda}p^\lambda.
\end{align*}

In particular,
$
g(1/2)=2\sqrt{p(1-p)}.
$ So,  by Lemma~\ref{lem:r1},
$$
r_1=-\log g(1/2)=-\frac12\log(4p(1-p)).
$$

By Theorem~\ref{thm:rn>r1},
$$
r_n\geq r_1+\frac{\eta_{n-1}}{2}.
$$

Choosing $\lambda=1/(2n)$ in the definition of $\eta_{n-1}$,
we obtain
\begin{align*}
\eta_{n-1}
&\geq -r_1
-\frac{n+1}{2n}\log g\left(\frac{n}{n+1}\right)-\frac{(n-1)(n+2)}{2n}
\log g\left(\frac{1}{n+2}\right).
\end{align*}

Since $g(\lambda)=g(1-\lambda)$, we get
\begin{align*}
r_n\geq {}&\frac{r_1}{2}
-\frac{n+1}{4n}\log g\left(\frac{1}{n+1}\right)-\frac{(n-1)(n+2)}{4n}
\log g\left(\frac{1}{n+2}\right),
\end{align*}
proving the result.

\subsection{Proof of Proposition~\ref{prop:binary_uninformative}}

Set $p=1/2+\varepsilon$ with $\varepsilon\to0$.
Then,
\begin{align*}
g(\lambda)=\frac12\Big[
&(1+2\varepsilon)^{1-\lambda}
(1-2\varepsilon)^\lambda+(1-2\varepsilon)^{1-\lambda}
(1+2\varepsilon)^\lambda
\Big].
\end{align*}

By a second-order Taylor expansion,
\begin{align*}
&(1+2\varepsilon)^{1-\lambda}
(1-2\varepsilon)^\lambda=1+2(1-2\lambda)\varepsilon
-8\lambda(1-\lambda)\varepsilon^2
+o(\varepsilon^2).
\end{align*}

The second term in $g(\lambda)$ is obtained by replacing $\varepsilon$
with $-\varepsilon$. Hence,
$$
g(\lambda)=1-8\lambda(1-\lambda)\varepsilon^2
+o(\varepsilon^2).
$$

In particular,
$$
r_1=-\log g(1/2)=2\varepsilon^2+o(\varepsilon^2).
$$

Therefore, for every fixed $\lambda\in[0,1]$,
$$
\frac{-\log g(\lambda)}{r_1}
\longrightarrow 4\lambda(1-\lambda).
$$

Applying this limit to the bound in
Proposition~\ref{prop:binary}, for every fixed $n\geq2$,
we obtain
\begin{align*}
\liminf_{p\to1/2}\frac{r_n}{r_1}
&\geq \frac32-\frac{n^2+n+1}{n(n+1)(n+2)}\geq\frac{29}{24},
\end{align*}
proving the result.
\subsection{Proof of Theorem~\ref{thm:network}}

First, we introduce a small adjustment of notation. Given the observation set $O(i)$, let $\pi_i(a^{t-1})=a_{O(i)}^{t-1}$ denote the restriction of the full action history to the actions observed by $i$, and let $\omega_i^{t-1}$ denote a possible realization of this observed history. For a fixed observed history $\omega_i^{t-1}$, let $\mathcal{S}_i(\omega_i^{t-1})$ be the set of $i$'s signal histories consistent with it. Since $i$ does not observe the full action history, there may be several full histories, $a^{t-1}$, such that $\pi_i(a^{t-1})=\omega_i^{t-1}$. We therefore define the set of joint signal histories of all other agents consistent with what $i$ observes as

$$
\mathcal{S}_{-i}(\omega_i^{t-1})
=
\bigcup_{a^{t-1}:\pi_i(a^{t-1})=\omega_i^{t-1}}
\prod_{k\neq i}\mathcal{S}_k(a^{t-1}).
$$

Agent $i$'s social log-likelihood ratio is then

$$
R_i(\omega_i^{t-1})
=
\log\frac{\mathbb{P}_H(\mathcal{S}_{-i}(\omega_i^{t-1}))}
{\mathbb{P}_L(\mathcal{S}_{-i}(\omega_i^{t-1}))}.
$$

Note that, to calculate these probabilities, agent $i$ must know what information each observed agent has and hence how that agent's actions are generated. Because these actions may themselves depend on the actions observed by other agents, this requires the observation structure to be common knowledge.

With this notation the proof follows the same structure as the proof of Theorem~\ref{thm:rn>r1}. Lemma~\ref{lem:r1} is unchanged. We only need to adjust Lemmas~\ref{lem:bound-two-terms} and \ref{lem:overlap} and Proposition~\ref{prop:eta-n} to account for the fact that agents observe only part of the action history.

\hypertarget{lem2prime}{}
\begin{lemma2prime}
Suppose that signals are symmetric. Then, for every $t\geq 2$, $$\mathbb{P}_H\left(L_i(t) + R_i^{}(\omega_i^{t-1})<0\right) \leq \exp(-r_1t)\sum_{\omega_i^{t-1}}\mathbb{P}_M(\mathcal{S}_i(\omega_i^{t-1}))\sqrt{\mathbb{P}_H(\mathcal{S}_{-i}(\omega_i^{t-1}))\mathbb{P}_L(\mathcal{S}_{-i}(\omega_i^{t-1}))}.$$
\end{lemma2prime}

\begin{proof}[Proof of Lemma~\hyperlink{lem2prime}{2$'$}]

The proof follows a similar argument as the proof of Lemma~\ref{lem:bound-two-terms}. The full action history $a^{t-1}$ is replaced by the observed history $\omega_i^{t-1}$, and, for $\theta\in\{H,L\}$,
$
\prod_{j\neq i}\mathbb{P}_\theta(\mathcal{S}_j(a^{t-1}))
$ is replaced by $
\mathbb{P}_\theta(\mathcal{S}_{-i}(\omega_i^{t-1})).
$

For a fixed observed history $\omega_i^{t-1}$, define
$$
\mathcal{B}_i^H(\omega_i^{t-1})
=
\left\{s_i^t:
s_i^{t-1}\in\mathcal{S}_i(\omega_i^{t-1}),
L_i(t)+R_i(\omega_i^{t-1})<0
\right\}.
$$

Independence of agent $i$'s signals from all other agents' signals gives
$$
\mathbb{P}_H\left(
L_i(t)+R_i(\omega_i^{t-1})<0,\omega_i^{t-1}
\right)
=
\mathbb{P}_H(\mathcal{B}_i^H(\omega_i^{t-1}))
\mathbb{P}_H(\mathcal{S}_{-i}(\omega_i^{t-1})).
$$

As in Lemma~\ref{lem:bound-two-terms}, the midpoint construction gives the bound analogous to \eqref{eq:bad-bound},
$$
\mathbb{P}_H(\mathcal{B}_i^H(\omega_i^{t-1}))
\leq
\exp(-r_1t)
\exp\left(-\frac{R_i(\omega_i^{t-1})}{2}\right)
\mathbb{P}_M(\mathcal{S}_i(\omega_i^{t-1})).
$$

Using the definition of $i$'s social log-likelihood ratio
and summing over $\omega_i^{t-1}$ proves the lemma.
\end{proof}

As before, define the auxiliary measures $q_H$ and $q_L$ as the full measures under which agent $i$'s signals are drawn from $\mathbb{P}_M$, while all other agents' signals are drawn from $\mathbb{P}_H$ and $\mathbb{P}_L$, respectively. Their marginals on $\omega_i^{t-1}$ satisfy
$$
q_H(\omega_i^{t-1})
=
\mathbb{P}_M(\mathcal{S}_i(\omega_i^{t-1}))
\mathbb{P}_H(\mathcal{S}_{-i}(\omega_i^{t-1})),
$$
and similarly for $q_L$. Hence,
$$
\mathbb{P}_H\left(L_i(t)+R_i(\omega_i^{t-1})<0\right)
\leq
\exp(-r_1t)
\sum_{\omega_i^{t-1}}
\sqrt{
q_H(\omega_i^{t-1})
q_L(\omega_i^{t-1})
}.
$$

\hypertarget{prop5prime}{}
\begin{prop5prime} Suppose that signals are symmetric.
For every nonempty subset $J\subseteq O(i)\setminus\{i\}$,
with $|J|=m$, there exist $C<\infty$ and
$\widetilde{\eta}_m>0$ such that
$$
q_H\left(\bigcap_{j\in J}\{a_{j,t-1}\neq a_H\}\right)
\leq C\exp(-\widetilde{\eta}_m(t-1)),
$$
and
$$
q_L\left(\bigcap_{j\in J}\{a_{j,t-1}\neq a_L\}\right)
\leq C\exp(-\widetilde{\eta}_m(t-1)).
$$
\end{prop5prime}

\begin{proof}[Proof of Proposition~\hyperlink{prop5prime}{5$'$}]
As in Proposition~\ref{prop:eta-n}, set $\tau=t-1$, fix $J$ with $|J|=m$,
and choose $K<\infty$ such that
$$
\{a_{j,\tau}\neq a_H\}
\subseteq
\{L_j(\tau)+R_j(\omega_j^{\tau-1})\leq K\}.
$$

The difference is that $R_j(\omega_j^{\tau-1})$ does not
generally factor across agents. However, by its definition,
\begin{align*}
\mathbb E_H[\exp(-R_j(\omega_j^{\tau-1}))]
&=\sum_{\omega_j^{\tau-1}}
\mathbb{P}_H( \mathcal{S}_j(\omega_j^{\tau-1}))
\mathbb{P}_L( \mathcal{S}_{-j}(\omega_j^{\tau-1}))=1,
\end{align*} since the corresponding sets of joint signal histories
form a partition.

Fix $\lambda\in[0,1/(2m)]$.
By Markov's inequality and the definition of $q_H$,
\begin{align*}
q_H\left(\bigcap_{j\in J}\{a_{j,\tau}\neq a_H\}\right) &\leq \exp(m\lambda K)
\mathbb E_{q_H}\left[
\exp\left(-\lambda\sum_{j\in J}
(L_j(\tau)+R_j(\omega_j^{\tau-1}))\right)
\right]\\
&=\exp(m\lambda K+r_1\tau)
\mathbb E_H\left[
\exp\left(-\frac{L_i(\tau)}2
-\lambda\sum_{j\in J}L_j(\tau)
-\lambda\sum_{j\in J}R_j(\omega_j^{\tau-1})\right)
\right].
\end{align*}

Applying H\"older's inequality with weights
$1-m\lambda$ and $\lambda$ for each $j\in J$,
using $E_H[\exp(-R_j(\omega_j^{\tau-1}))]=1$ and independence
of private signals, we obtain
\begin{align*}
&q_H\left(\bigcap_{j\in J}\{a_{j,\tau}\neq a_H\}\right)\leq \exp(m\lambda K+r_1\tau)
g\left(\frac{1}{2(1-m\lambda)}\right)^{(1-m\lambda)\tau}
g\left(\frac{\lambda}{1-m\lambda}\right)^{m(1-m\lambda)\tau}.
\end{align*}

We therefore define
\begin{align*}
\widetilde\eta_m
=\max_{0\leq\lambda\leq1/(2m)}
\Bigg\{
&-r_1
-(1-m\lambda)\log g\left(\frac{1}{2(1-m\lambda)}\right)-m(1-m\lambda)\log g\left(\frac{\lambda}{1-m\lambda}\right)
\Bigg\}.
\end{align*}

As in Proposition~\ref{prop:eta-n}, the expression inside the maximum
equals zero at $\lambda=0$, and its derivative there is
$m(\mathbb E_H[l]-r_1)>0$. Hence, $\widetilde\eta_m>0$.

Choosing the maximizing $\lambda$ and absorbing the constant
factors into $C$ gives
$$
q_H\left(\bigcap_{j\in J}\{a_{j,t-1}\neq a_H\}\right)
\leq Ce^{-\widetilde\eta_m(t-1)}.
$$

By signal symmetry, the same argument applies under $q_L$.
\end{proof}

\hypertarget{lem3prime}{}
\begin{lemma3prime} Suppose that signals are symmetric.
Let $k_i=|O(i)|-1\geq 1$. Then, there exists $C'<\infty$
such that
$$
\sum_{\omega_i^{t-1}}
\sqrt{q_H(\omega_i^{t-1})q_L(\omega_i^{t-1})}
\leq C'\exp\left(-\frac{\widetilde\eta_{k_i}}{2}(t-1)\right).
$$

\end{lemma3prime}

\begin{proof}[Proof of Lemma \hyperlink{lem3prime}{3$'$}] 
The proof follows the same argument as Lemma~\ref{lem:overlap}, replacing
the full action histories by the histories observed by $i$,
and Proposition~\ref{prop:eta-n} by Proposition~\hyperlink{prop5prime}{5$'$}. Splitting histories
according to the last actions of the $k_i$ observed agents
and applying Cauchy--Schwarz gives
$$
\sum_{\omega_i^{t-1}}
\sqrt{q_H(\omega_i^{t-1})q_L(\omega_i^{t-1})}
\leq C\sum_{m=0}^{k_i}\binom{k_i}{m}
\exp\left(
-\frac{\widetilde\eta_m+\widetilde\eta_{k_i-m}}{2}(t-1)
\right).
$$

The concavity argument from Lemma~\ref{lem:overlap}, with
$1+\lambda-x$ replaced by $1-x$, gives
$\widetilde\eta_m+\widetilde\eta_{k_i-m}
\geq\widetilde\eta_{k_i}$, implying the desired inequality.
\end{proof}

Applying Lemmas~\hyperlink{lem2prime}{2$'$} and~\hyperlink{lem3prime}{3$'$}, as in the proof of Theorem~\ref{thm:rn>r1}, gives
$$
r^i\geq r_1+\frac{\widetilde\eta_{k_i}}{2}>r_1.
$$

Finally, the constants $\widetilde\eta_m$ are strictly increasing
in $m$. This follows by 
applying the same strict concavity argument as in the proof of
Theorem~\ref{thm:rn>r1}, completing the proof.

\end{document}